\documentclass[letterpaper,10pt]{article}
\usepackage{opticameet3}
\usepackage{graphicx}
\usepackage{booktabs}
\usepackage{xcolor}
\usepackage[normalem]{ulem}
\definecolor{ReviewRed}{RGB}{177,36,42}
\definecolor{ReviewBlue}{RGB}{18,83,164}

\usepackage[colorlinks=true,bookmarks=false,citecolor=blue,urlcolor=blue]{hyperref}
\usepackage[nohyperlinks]{acronym}
\acrodef{DAS}[DAS]{distributed acoustic sensing}
\acrodef{DWDM}[DWDM]{dense wavelength-division multiplexing}
\acrodef{ROADM}[ROADM]{reconfigurable optical add-drop multiplexer}
\acrodef{ASE}[ASE]{amplified spontaneous emission}
\acrodef{SSMF}[SSMF]{standard single-mode fibre}
\acrodef{OCM}[OCM]{optical channel monitor}
\acrodef{ASD}[ASD]{amplitude spectral density}
\acrodef{RMS}[RMS]{root-mean-square}
\acrodef{OSA}[OSA]{optical spectrum analyser}
\acrodef{QoT}[QoT]{quality of transmission}
\acrodef{ASN}[ASN]{Alcatel Submarine Networks}

\newcommand\authormark[1]{\textsuperscript{#1}}
\usepackage{multicol}

\newcommand{\figorbox}[3]{%
  \IfFileExists{figures/#1}{\includegraphics[width=#2]{figures/#1}}%
  {\fbox{\parbox[c][#3][c]{#2}{\centering\small\textcolor{gray}{figures/\detokenize{#1}}}}}}

\makeatletter
\long\def\@makecaption#1#2{\small\vskip\abovecaptionskip
  \sbox\@tempboxa{#1. #2}%
  \ifdim\wd\@tempboxa>\hsize #1. #2\par\else\hb@xt@\hsize{\hfil\box\@tempboxa\hfil}\fi
  \vskip\belowcaptionskip\normalsize}
\makeatother
\begin{document}

\title{Experimental Study of Co- and Counter-Propagating \acs*{DWDM} Penalties on \acs*{DAS} Noise Floor in a Three-\acs*{ROADM} Metro Network}
\vspace{-4mm}
\author{
Pardis Yavari\authormark{1,*},
Peyman Pahlevanzadeh\authormark{1}, 
Tian Tian\authormark{1},
Giacomo Borraccini\authormark{1},
Marco~Ruffini\authormark{1}
}
\address{
\authormark{1}School of Computer Science and Statistics, IRIS research group, Trinity College Dublin, Ireland
}
\email{\authormark{*}yavarip@tcd.ie}

\vspace{-6mm}
\begin{abstract}
We show that nonlinear \acs*{DWDM}-induced \acs*{DAS} noise-floor penalties in a 75 km three-\acs*{ROADM} network are larger in counter-propagation, contrary to \acs*{DAS}-induced \acs*{DWDM} impairments, and exhibit a strong dependence on per-channel power and channel count.
%
%
%




\end{abstract}

\vspace{-4mm}
\section{Introduction}
\vspace{-2mm}

\Ac{DAS} enables deployed telecom fibres to function as spatially distributed vibration sensors, supporting applications ranging from infrastructure monitoring to city-scale seismic source mapping~\cite{liu2025}. Sharing fibres with traffic using \ac{DWDM} allows \ac{DAS} to operate alongside optical communications without requiring dedicated sensing fibres~\cite{wang2024}.

Previous \ac{DAS}--\ac{DWDM} coexistence studies have mainly focused on
the impact of \ac{DAS} interrogation pulses on data transmission.
High-peak-power \ac{DAS} pulses can impair coherent \ac{DWDM} channels
through fibre nonlinearities, including nonlinear polarisation rotation, cross-phase modulation and Raman-induced power transfer~\cite{wang2026}. Pulse-compression interrogators,
such as the \ac{ASN} OptoDAS system used here, employ long linearly
frequency-modulated pulses to achieve high probe energy at
relatively low peak power~\cite{waagaard2021}. Such systems
have been shown to coexist with coherent \ac{DWDM} transmission
with negligible penalties under suitable conditions~\cite{wang2026}.
However, the reverse interaction, the impact of \ac{DWDM} traffic
on \ac{DAS} sensing performance, has received less attention.
A recent 20~km single-span experiment found little change
in the \ac{DAS} noise floor under C+L-band \ac{DWDM} traffic in either
propagation direction~\cite{hernandez2026}.

Single-span results, however, may not carry over to wide-area deployments: for \ac{DAS} to scale across urban networks and beyond, it must share fibres with \ac{DWDM} traffic over multi-span, \ac{ROADM}-based metropolitan networks, which introduces additional challenges.
In this case the \ac{DAS} channel needs to bypass \acp{ROADM}, using passband filters before and after each \ac{ROADM}. As a consequence, while \ac{DWDM} channels are re-amplified at each node, \ac{DAS} interrogation pulses bypass the \ac{ROADM} amplifiers and experience cumulative attenuation, with additional lumped loss at the filters, changing the relative signal powers along the link. Although previous work has demonstrated simultaneous \ac{DAS} and coherent data transmission~\cite{horvath2025}, the effect of controlled \ac{DWDM} loading on the \ac{DAS} noise floor in multi-span \ac{ROADM} networks remains largely unexplored.

In this work, we measure the \ac{DAS} noise floor along a 75~km, three-\ac{ROADM} network on the OpenIreland testbed under \ac{DWDM} loading shaped from \ac{ASE}, in co- and counter-propagation scenarios. We vary the channel count (2--64) and the per-channel power (0 to +10~dBm/ch), and refer every condition to recordings without \ac{DWDM}. Contrary to \ac{DAS}-induced \ac{DWDM} impairments, the penalty is larger in counter-propagation, where it extends from the third \ac{ROADM} through the second and beyond; in co-propagation it is confined to a few kilometres around the second \ac{ROADM}, where it reaches 6.7~dB, but almost disappears in whole-link averages. The penalty grows with both the per-channel power and the channel count, but much faster with the former. Coexistence should therefore be assessed in both directions with spatially resolved, rather than link-averaged, noise-floor measurements.



\vspace{-2mm}
\section{Experimental Setup}
\vspace{-2mm}

\begin{figure}[t]
\centering
\noindent\raisebox{3.0cm}[0pt][0pt]{\small\textbf{(a)}}\hspace{1mm}\figorbox{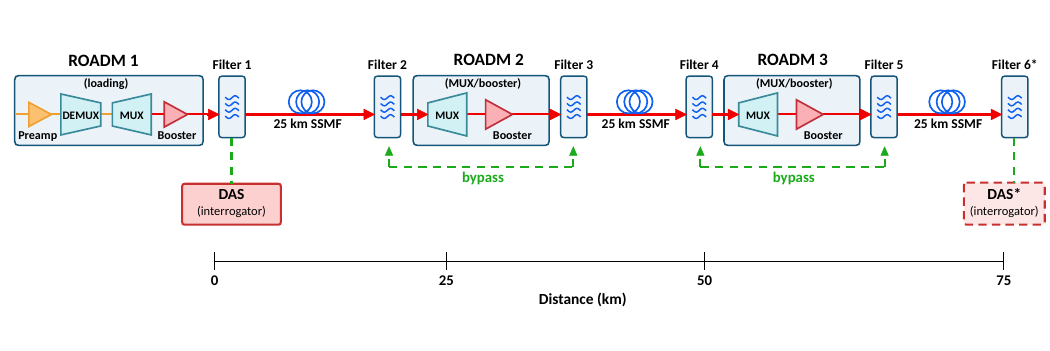}{0.86\linewidth}{2.6cm}\\[-1mm]
\begin{minipage}[c]{0.39\linewidth}\figorbox{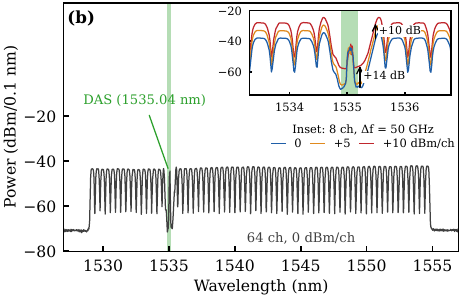}{\linewidth}{4.0cm}\end{minipage}\hfill
\begin{minipage}[c]{0.58\linewidth}\refstepcounter{figure}\label{fig:setup}\small\textbf{Fig.~\thefigure.}
(a) Three-span \acs*{ROADM} testbed. \acs*{SSMF}: \acl*{SSMF}; elements marked * are used only for counter-propagation. (b) End-of-link \acf*{OSA} spectrum (0.1~nm resolution) for 64 channels at 0~dBm/ch, 50~GHz grid, \acs*{DAS} slot shaded; inset: 8 channels at $\Delta f=50$~GHz, 0, +5 and +10~dBm/ch; arrows mark the rise from 0 to +10~dBm/ch. Channels fill the 50~GHz grid outwards from the \acs*{DAS} slot; as the band starts at 1529~nm, larger loads extend mainly to longer wavelengths.\end{minipage}
\end{figure}
In this experiment we use three Lumentum ROADM-20 units connected by three 25~km \ac{SSMF} spools, as shown in Fig.~\ref{fig:setup}(a). \ac{ROADM}\,1 generates \ac{ASE}-shaped \ac{DWDM} loading by shaping its pre-amplifier output into channels on a 50~GHz grid using wavelength-selective switches. \acp{ROADM}\,2 and 3 re-amplify and forward the channels. All boosters operate in constant-gain mode, and gains and attenuators are set so that every channel has the same target power (0, +5 or +10 dBm/ch) after each booster, equalised to within 0.5 dB as measured by the internal \ac{OCM} of each \ac{ROADM}. The measured \ac{DWDM} spectra are shown in Fig.~\ref{fig:setup}(b).

The \ac{DAS} system used here is a commercial OptoDAS interrogator operating
at $f_\mathrm{DAS}=195.30$~THz ($\lambda_\mathrm{DAS}=1535.04$~nm),
with linearly frequency-swept pulses~\cite{waagaard2021}, repeated at 1.25~kHz. Three-port filters before and after each \ac{ROADM} route the \ac{DAS} wavelength around the amplifiers. 
In this way the \ac{DAS} shares all three 25~km spans with the data but bypasses the \ac{ROADM} amplifiers. 
In co-propagation the \ac{DAS} is injected at filter 1 after \ac{ROADM}\,1; in counter-propagation it is connected at filter 6 at the end of the link. 

We vary the number of channels $N$ (2--64, placed contiguously on the 50~GHz grid on both sides of the DAS slot), and the target per-channel power (0, +5 and
  +10~dBm/ch). We test 0~dBm/ch for all channel counts, +5~dBm/ch for up to 32 channels, and +10~dBm/ch for up to 8 channels. Each condition is recorded for 120~s and repeated 3 times in randomised order with baseline reference recordings taken before and after each repeat without \ac{DWDM} loading (pre-amplifier and boosters off).

As in~\cite{hernandez2026}, we evaluate the \ac{DAS} noise floor (the self-noise defined in~\cite{seafom}) using the strain \ac{ASD}, estimated for each \ac{DAS} channel using Welch's method. The noise floor is summarised as the \ac{RMS} strain noise over 20--625~Hz, $R=(\int_{20}^{625}\mathrm{ASD}^{2}\,\mathrm{d}f)^{1/2}$, in n$\varepsilon$. The noise-floor penalty relative to the no-\ac{DWDM} reference is $\Delta R=20\log_{10}(R_\mathrm{loaded}/R_\mathrm{ref})$ in dB, where $R_\mathrm{loaded}$ is the \ac{RMS} strain noise with \ac{DWDM} loading and $R_\mathrm{ref}$ is the time-weighted geometric mean of the two bracketing no-\ac{DWDM} measurements. 
Fig.~\ref{fig:spatial-direction} uses whole-link recordings with a 32.7~m gauge length; Fig.~\ref{fig:params} comes from separate sessions, so absolute penalties differ from those of Fig.~\ref{fig:spatial-direction}. Assuming independent noise contributions, the added noise power is $R_\mathrm{add}^2=R_\mathrm{loaded}^2-R_\mathrm{ref}^2$.


\vspace{-2mm}
\section{Results and Discussion}
\vspace{-2mm}

\begin{figure}[t!]
\centering
\begin{minipage}[c]{0.64\linewidth}\figorbox{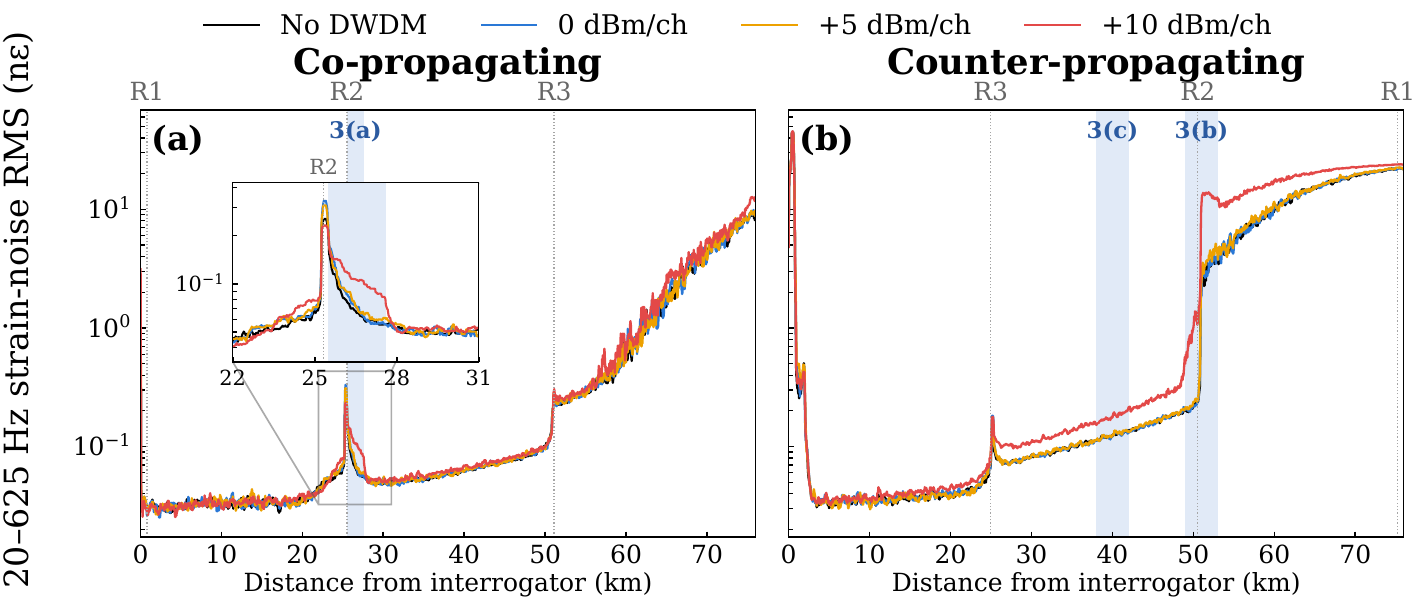}{\linewidth}{6.0cm}\end{minipage}\hfill
\begin{minipage}[c]{0.34\linewidth}\refstepcounter{figure}\label{fig:spatial-direction}\small\textbf{Fig.~\thefigure.}
Absolute 20--625~Hz strain-noise \acs*{RMS} versus distance for $N=8$ channels at $\Delta f=50$~GHz, without \acs*{DWDM} and at 0, +5 and +10~dBm/ch: (a) co-propagating, (b) counter-propagating. Curves are medians over repeats; R1--R3 mark the \acs*{ROADM} positions. At +10~dBm/ch the excess is confined to \acs*{ROADM}\,2 in (a) and extends from R3 beyond R2 in (b). Shaded bands mark the windows analysed in Fig.~\ref{fig:params}. Inset in (a): zoom around \acs*{ROADM}\,2 (22--31~km).\end{minipage}

\end{figure}

\textbf{Spatial pattern and propagation direction.}
Without \ac{DWDM} (Fig.~\ref{fig:spatial-direction}), the noise floor rises
by more than two orders of magnitude along the link, from about
0.03~n$\varepsilon$ near the interrogator to 10--20~n$\varepsilon$ at the far
end: the probe and the Rayleigh-backscattered signal are attenuated along the outward and return paths, respectively, so the receiver noise becomes increasingly large compared with the
weakening backscattered light~\cite{waagaard2021}. 
The lumped loss of the bypass filters, also traversed twice, adds a step and a local spike in the noise floor at \acp{ROADM}\,2 and 3.

\begin{figure}[!t]
\begin{minipage}[c]{0.64\linewidth}\figorbox{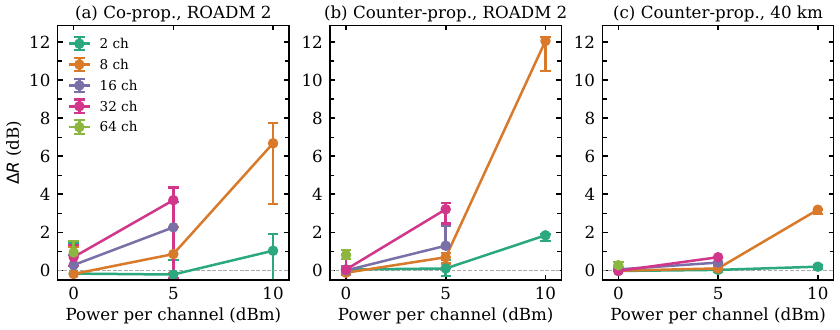}{\linewidth}{2.2cm}\end{minipage}\hfill
\begin{minipage}[c]{0.34\linewidth}\refstepcounter{figure}\label{fig:params}\small\textbf{Fig.~\thefigure.}
$\Delta R$ versus per-channel launch power for (a)~co-propagating \acs*{DWDM} at \acs*{ROADM}\,2 (${\sim}26$\,km), (b)~counter-propagating at \acs*{ROADM}\,2 (${\sim}51$\,km) and (c)~counter-propagating at 40\,km (mid-span\,2); 50\,GHz spacing, colours denote $N$. Markers: median; bars: full range over repeats.\end{minipage}
\end{figure}

From Fig.~\ref{fig:spatial-direction} we can also see that loading 8 channels at 0 and +5~dBm/ch adds no significant noise, but at +10~dBm/ch the \ac{DWDM}-induced excess clearly depends on the propagation direction. In counter-propagation, the channels travel towards the interrogator together with the Rayleigh return, so any in-band light they generate reaches the receiver and competes with the backscattered light. Its relative impact then grows wherever the backscattered light weakens: the excess steps up at the bypass loss of \ac{ROADM}\,3, rises with the baseline along span\,2 and peaks at \ac{ROADM}\,2, where the additional bypass loss pushes the backscattered light towards the receiver’s sensitivity limit; beyond it the penalty decreases as the floor itself saturates. In co-propagation the channels travel away from the receiver,
and no span-wide excess appears; only a local excess remains around
\ac{ROADM}\,2. The difference points to the propagation direction rather than the sensing distance alone: co-propagating \ac{ROADM}\,3 lies at a similar distance (51~km)
to counter-propagating \ac{ROADM}\,2 but shows no comparable excess. Two observations point to nonlinear mixing products of the re-amplified
channels as the source of this in-band light: the penalty grows much
faster than the per-channel power (Fig.~\ref{fig:params}), and the
background next to the \ac{DAS} slot rises by 14~dB when the channels rise
by 10~dB (Fig.~\ref{fig:setup}(b), inset). 

Our results show that unlike DAS-induced DWDM impairments, which are stronger in co-propagation~\cite{wang2026}, the DWDM-induced DAS penalty is larger in counter-propagation.
This follows from the fact that the DAS receiver detects the Rayleigh backscatter rather than the forward pulse. In the counter-propagating configuration, the backscattered signal therefore travels in the same direction as the DWDM channels, allowing nonlinear interaction to accumulate along the fibre.


\textbf{Power and channel count.} Fig.~\ref{fig:params} shows how the penalty depends on the loading and power. At a typical launch power of 0~dBm/ch, it remains small for all channel counts, consistent with the single-span results of~\cite{hernandez2026}. At higher loads, however, the way the total power is distributed among the channels matters: concentrating it in a few strong channels is more harmful than spreading it over many weaker ones, as 8 channels at +10~dBm/ch give a larger penalty than 32 channels at
+5~dBm/ch, although both carry a similar total power. 
This is because the added noise grows much faster than the per-channel power, as expected for a nonlinear effect. 
At a fixed per-channel power, adding channels still increases the penalty, but far less than raising their power. The propagation direction, in contrast, matters mainly at high power: at +5~dBm/ch both directions give similar penalties, whereas at +10~dBm/ch the penalty at \ac{ROADM}\,2 is clearly larger in counter-propagation (12.1 vs
6.7~dB). In the middle of span\,2 (Fig.~\ref{fig:params}(c)), the
counter-propagating penalty is much smaller, confirming that it builds up towards \ac{ROADM}\,2, as seen in Fig.~\ref{fig:spatial-direction}(b).

\vspace{-2mm}
\section{Conclusion}
\vspace{-2mm}


This work showed that, contrary to \ac{DAS}-induced \ac{DWDM} impairments~\cite{wang2026}, the penalty imposed by \ac{DWDM} channels on the \ac{DAS} noise floor is larger in counter-propagation (12.1 vs 6.7~dB at \ac{ROADM}\,2) and builds up along the span towards \ac{ROADM}\,2. 
It depends on per-channel launched power, and increases with the number of channels. It is clearly a non-linear interaction, as the added noise power grows much faster than the per-channel power, consistent with nonlinear noise transfer from the \ac{DWDM} channels.

Further investigation of the optical spectrum within the DAS slot, the received Rayleigh-backscatter SNR, and the dependence on spectral separation would help distinguish nonlinear coupling from residual optical crosstalk.

\ac{DAS}–\ac{DWDM} coexistence in \ac{ROADM} networks therefore involves a trade-off: co-propagation favours the \ac{DAS} noise floor, whereas counter-propagation favours \ac{DWDM} \ac{QoT}, and the choice should be carefully assessed and informed by spatially resolved measurements.


{\footnotesize
\noindent\textbf{Acknowledgments.} This work was supported by EU Horizon Europe project ICON (101189703), Research Ireland  Grants 22/FFP-A/10598 (Twilight), 18/RI/5721 (OpenIreland) and 23/RC/13506 (RINN AI).}

{\footnotesize
\begin{multicols}{2}

\end{multicols}}

\end{document}